\documentclass[10pt,conference]{IEEEtran}
\IEEEoverridecommandlockouts

\usepackage{cite}
\usepackage{amsmath,amssymb,amsfonts}
\usepackage{algorithmic}
\usepackage{booktabs}
\usepackage{array}
\usepackage{csquotes}
\usepackage{graphicx}
\usepackage{textcomp}
\usepackage{xcolor}
\usepackage{hyperref}
\usepackage{tabularx}   
\usepackage{multirow}   
\usepackage{listings}
\usepackage{xspace}
\usepackage{siunitx}

\def\BibTeX{{\rm B\kern-.05em{\sc i\kern-.025em b}\kern-.08em
T\kern-.1667em\lower.7ex\hbox{E}\kern-.125emX}}
\begin{document}

    \newboolean{showcomments}
    \setboolean{showcomments}{true}  
    \ifthenelse{\boolean{showcomments}}
    {\newcommand{\nnote}[2]{
        \fbox{\bfseries\sffamily\scriptsize#1}
        {\sf\small$\blacktriangleright$\textit{#2}$\blacktriangleleft$}
    }
    }
    {\newcommand{\nnote}[2]{}
    \newcommand{\cvsversion}{}
    }
    \newcommand\TODO[1]{\nnote{\textcolor{red}{TODO}}{#1}}
    \newcommand\TODOM[1]{\nnote{\textcolor{green}{TODO Martin}}{#1}}
    \newcommand\TODOC[1]{\nnote{\textcolor{yellow}{TODO Christian}}{#1}}
    \newcommand\TODOK[1]{\nnote{\textcolor{violet}{TODO Kathi}}{#1}}
    \newcommand\change[1]{\textcolor{black}{#1}}
    \newcommand\changeFeedback[1]{\textcolor{black}{#1}}

    \lstset{
        language=XML,
        morekeywords={build,plugins,plugin,dependency,groupId,artifactId,version,scope,dependencies,exclusions,exclusion},
        basicstyle=\footnotesize\ttfamily,
        captionpos=b,
        columns=fixed,
        keepspaces=true,
        frame=single,
        breaklines=true,
        postbreak=\raisebox{0ex}[0ex][0ex]{\ensuremath{\hookrightarrow\space}},
        showstringspaces=false,
        escapeinside={(*@}{@*)},
    }

    \newcommand{\etal}{\textit{et~al.}\xspace}
    \newcommand{\ie}{\textit{i.e.,}\xspace}
    \newcommand{\eg}{\textit{e.g.}\xspace}

    \newcommand{\figref}[1]{Figure~\ref{#1}\xspace}
    \newcommand{\chapref}[1]{Chapter~\ref{#1}\xspace}
    \newcommand{\defref}[1]{Definition~\ref{#1}\xspace}
    \newcommand{\lstref}[1]{Listing~\ref{#1}\xspace}
    \newcommand{\secref}[1]{Section~\ref{#1}\xspace}
    \newcommand{\tabref}[1]{Table~\ref{#1}\xspace}

    \title{How Often and How Early Are Specifications Revised in Spec-Driven Development?\\

    \thanks{This research was funded in whole or in part by the Austrian Science Fund (FWF) 10.55776/P36698. For open access
    purposes, the author has applied a CC BY public copyright license to any author accepted manuscript version arising
    from this submission. The research was supported by the Austrian ministries BMIMI, BMWET and the State of Upper
    Austria in the frame of the SCCH COMET competence center INTEGRATE (FFG 892418).}
    }

    \author{
        \IEEEauthorblockN{
            Katharina Stengg, Alexander Lercher, Clemens Bauer,\\
            Christoph Hüttner, Christian Macho, and Martin Pinzger
        }
        \IEEEauthorblockA{
            University of Klagenfurt\\
            Klagenfurt, Austria\\
            firstname.lastname@aau.at
        }
    }

    \maketitle

    \newcommand{\RQOne}{How prevalent are specification files
    associated with multiple commits across SDD tools?}

    \newcommand{\RQTwo}{How often is the content of specification files associated
    with multiple commits revised across
    SDD tools?}

    \newcommand{\RQThree}{When are specification files associated
    with multiple commits first revised across SDD tools?}

    \newcommand{\rqbox}[2]{\par\smallskip\noindent\textbf{RQ#1:} \emph{#2}\par\smallskip}

    \begin{abstract}
         Spec-driven development (SDD) shifts software development from a code-centric to a specification-centric approach.
         First, a specification is written, and then the code is generated based on this specification.

        Existing SDD tools follow different principles.
         Some use specifications mainly to guide initial development, others
         co-evolve code and specifications, or iteratively improve specifications without manually
         modifying the code, which is generated entirely by coding agents.
         These different principles may affect whether and when specifications are revised during development.

         In this paper, we investigate how frequently specifications in the SpecMine dataset are associated with multiple commits and examine how often and how early their content is first revised across different SDD tools.

         We found that 29.7\% of the analyzed specifications are associated with multiple commits.
         Among the analyzed specifications with multiple commits, over 92\% have undergone at least one content revision, with nearly half estimated to be revised within the first day.
         Revision patterns vary substantially across SDD tools, highlighting the importance of accounting for tool-specific setups and guidelines in
         empirical studies of SDD.
    \end{abstract}


    \section{Introduction}\label{sec:introduction}

Recent advances in artificial intelligence (AI) for code
generation have led to a shift from a code-centric to a more
specification-centric approach, motivating spec-driven
development (SDD).
Specifying expected behavior before implementation is also
central to test-driven development
(TDD)~\cite{TDD2003Beck} and behavior-driven development
(BDD)~\cite{BDD2011SolisWang}.
This idea has gained renewed attention due to the gap
between developer intent and AI-generated
code~\cite{AligningRequirements2026TianAndChen, SDD2026Piskala}.
SDD aims to reduce this gap and minimize ambiguity by
requiring explicit requirements in a specification
file~\cite{SDD2026Piskala}.

Over the software lifecycle, requirements evolve, with some requirements changing substantially more
than others~\cite{CausesAndEffectsOfRequirementsChange2012McGeeAndGreer}.
However, SDD tools differ in how specifications are maintained
as software evolves.
Examples include the spec-as-source approach, where the
specification is the only artifact a developer writes
and changes, while the code is fully generated by a large language model (LLM), and the spec-anchored approach, where the
specification and code are intended to remain synchronized throughout software evolution~\cite{SDD2026Piskala}.
Beyond guiding initial implementation, specifications help preserve developer intent
and serve as a reference throughout software evolution
\cite{SDD2026Piskala, SpecDrivenDevelopmentDataset2026Agarwal}.

Agarwal \etal~\cite{SpecDrivenDevelopmentDataset2026Agarwal} introduced the SpecMine dataset~\cite{specmine2027},
containing 470,795 specification files from 73,030 GitHub repositories.
In a detailed study of 266 repositories, they found that 81.5\% of specification files are referenced by only one commit.
However, commit counts alone do not reveal whether or when specification content is revised.
Using the full SpecMine dataset, we extend their analysis
by investigating the prevalence and timing of specification revisions across SDD tools.

We first examine how common multiple commits are across
SDD tools using specification files with an available commit history from the
SpecMine dataset to answer

\rqbox{1}{\RQOne}

We found that 29.7\% of the analyzed specification files
are associated with multiple commits, with substantial
variation across SDD tools.
To investigate whether these commits involve content
revisions, we compare historical file versions of 10,000
randomly sampled specifications with multiple commits to answer

\rqbox{2}{\RQTwo}

We found that over 92\% of the analyzed specifications
with multiple commits are revised at least once.
Finally, we analyzed the time from the first recorded commit to the first observed content revision to answer

\rqbox{3}{\RQThree}

Using the Kaplan--Meier estimator for specification files without observed content revision,
we found that nearly half of the analyzed specifications
are estimated to be first revised within one day of their initial commit,
with revision timing varying across SDD tools.

Our findings show that specifications with multiple commits are often revised shortly after their first recorded commit.
The differences across SDD tools suggest that specification evolution should be studied separately for each tool.

The remainder of the paper is structured as follows:
Section~\ref{sec:related-work} reviews related work,
Section~\ref{sec:approach} describes the data preparation and study design, and Section~\ref{sec:eval} presents
the results, implications, and threats to validity.
Section~\ref{sec:ethics} addresses ethical implications,
and Section~\ref{sec:conclusion} concludes the paper and outlines future work.
The replication package is available online\footnote{\url{https://doi.org/10.5281/zenodo.25578846}}.
    \section{Related Work}\label{sec:related-work}
Prior work in empirical software engineering has investigated requirements change management~\cite {RequirementsChangeManagement2018JayatillekeAndLai},
requirements volatility~\cite{SELifeCycleRequirementVolatility2004Nurmuliani}, and the causes and effects of requirement changes~\cite{CausesAndEffectsOfRequirementsChange2012McGeeAndGreer}.
In the context of AI-supported software development, Korn~\cite{ImpactOfRequirementsQualityOnLLMSE2025Korn} analyzed the impact of requirements for LLM-supported software engineering.
Piskala~\cite{SDD2026Piskala} described different approaches
to maintaining specifications in SDD, ranging from
specifications written only for initial development to specifications that co-evolve with code.
Agarwal~\etal~\cite{SpecDrivenDevelopmentDataset2026Agarwal}
identified challenges in keeping specifications up to date
as software evolves and investigated commit activity
of specification files.
However, commit activity alone does not reveal whether
specification content is revised or when the first revision
occurs.
As specifications are used to guide AI-generated code in SDD~\cite{SDD2026Piskala}, understanding how often and how early they change is important for studying their role in practice.
We address this gap by investigating the prevalence and
timing of specification revisions across SDD tools.
    \section{Study Design}\label{sec:approach}
This section presents the data preparation and study design of the experiments performed to answer our research questions.

\subsection{Population}\label{subsec:population}
We used SpecMine~\cite{specmine2027} v1.0, the July 2026 snapshot,\footnote{\url{https://doi.org/10.5281/zenodo.22102779}}
which contains 470,795 specification files from 73,030 GitHub
repositories, of which the original
authors studied 266 in depth~\cite{SpecDrivenDevelopmentDataset2026Agarwal}.
Specification-specific information, such as header depth
and the presence of acceptance criteria, is available for
the latest version of each specification file.
As we were interested in early specification revisions rather
than their latest versions alone, additional data
preparation was necessary.

To obtain a consistent study population, we applied the following
selection criteria.
First, we excluded Kiro artifacts because they are represented
separately in SpecMine.
Second, for specification files of the tool OpenSpec, we retained only living specifications,
excluding proposed and archived changes.
After filtering, 269,093 specification files remained.

We then extracted the commit histories of these specification files.
Commits with invalid or missing author timestamps were excluded,
and commits listed more than once for the same specification
file were kept only once.
For each specification file, we then ordered the commits
chronologically by their author timestamps and assigned
sequential indices, with 0 representing the initial
observed commit, 1 the first observed subsequent commit,
and so on.
Of these specification files, 268,310 had an
available commit history.

\subsection{Tool Attribution}
SpecMine assigns each specification file to an SDD tool based
on its file path, for example the folder a tool creates.
Excluding Kiro as described above, this covers 17 tools: OpenSpec, Spec Kit, caffeine.ai, Conductor,
Trae, OpenCode, \texttt{.specs}, Claude Code, Agent OS, MoAI-ADK,
SpecWeave, Kitty Specs, Codex, ZenFlow, GSD, Cursor, and Kilo Code.
Files whose path matches no tool are grouped by location into
four categories: \texttt{specs/}, \texttt{docs/}, the repository
root, and other paths.
We used these assignments unchanged.
For RQ2 and RQ3, we additionally grouped tools with fewer than
100 analyzed files into an \emph{Other tools} category.
Our replication package lists every file with its path and
assigned category, so the tool and location distributions can
be reproduced.

Among the 268,310 specification files with a commit history,
the most common tools are OpenSpec (27.2\%), Spec Kit (20.3\%),
and caffeine.ai (5.3\%), while 39.7\% have no tool marker.

\subsection{Are specifications linked to multiple commits? (RQ1)}
To answer RQ1, we analyzed the commit histories of all 268,310 specification files with an available commit history. 
We computed the share of specification files with multiple commits,
both overall and per SDD tool.
Specification files with multiple commits then formed the sampling population
for answering RQ2 and RQ3.

\subsection{Are specifications revised? (RQ2)}
To answer RQ2, we determined whether specifications with
multiple commits underwent at least one content revision.
Due to the computational and time requirements associated
with retrieving historical file contents, we selected
a random sample of 10,000 specification files with multiple commits.
This sample yields a worst-case margin of error
of $\pm 0.92$ percentage points at a 95\% confidence level.
In our random sample, the shares of OpenSpec, Spec Kit,
caffeine.ai, and files without a tool marker are 33.2\%,
14.7\%, 6.2\%, and 40.6\%, respectively.

We refer to changes to specification content as
\emph{content revisions}.
For each sampled specification file, we defined $t_0$
as its earliest recorded commit and $t_1$ as the first
subsequent commit whose normalized textual content differs
from that at $t_0$.
We examined subsequent commits chronologically and compared
each available file version against the initial version.
Thus, $t_1$ represents the first observed content revision
relative to $t_0$, rather than necessarily the first
revision in the file's complete history.

We excluded specifications with unavailable initial versions
as well as template and test-fixture files, as the latter
do not describe a project's own specification.

To distinguish content revisions from cosmetic
modifications, we applied heuristic text normalization
before comparing specification versions.
The normalization standardizes Unicode characters,
letter case, line endings, and whitespace, and removes
emojis, HTML comments, and selected Markdown formatting.
It preserves wording, link targets, checkbox states,
strikethrough markers, and underscores within technical
identifiers.
Consequently, differences solely in formatting, including decorative status icons,
are not considered content revisions.
Deletions without content changes do not count as content revisions.

We computed the share of specification files with at least one content revision overall and per SDD tool, using
95\% Wilson score confidence intervals~\cite{Wilson1927Wilson} due to varying per-tool sample sizes and proportions close to 1.

\subsection{When are specifications revised? (RQ3)}
To answer RQ3, we used the same set of specifications as for RQ2.
For specifications with an observed content revision, we measured
the elapsed time from the first commit containing the specification
($t_0$) to its first content revision ($t_1$).
Specifications without an observed content revision were treated
as right-censored, accounting for differences in observation
duration.
For these specifications, observation ended at the commit history
retrieval date, the dataset cutoff if the retrieval date was
unavailable, or at the file's inferred deletion date.
We inferred deletion from missing versions at the end of the
recorded history.
Using the complement of the Kaplan--Meier survival
estimate~\cite{IncompleteObservations1958KaplanandMeier},
we estimated the proportion of specifications revised within
1, 30, 60, and 90 days, overall and per SDD tool.
We omitted estimates for time points at
which fewer than 30 specifications were still under observation
without an observed content revision.
    \section{Results}\label{sec:eval}
This section discusses the results of our experiments performed to answer our three research questions.

\subsection{Are specifications linked to multiple commits? (RQ1)}

Among the 268,310 specification files with a commit history, 79,677
(29.7\%) have multiple recorded commits.
This share varies across SDD tools.
Specification files associated with MoAI-ADK (66.8\%) and Kitty Specs (48.7\%) most frequently have
multiple commits, whereas those associated with Codex (2.9\%), Trae (10.5\%), and Conductor (11.8\%) rarely do.
Among the two most prevalent tools, 37.3\% of OpenSpec and 21.6\% of
Spec Kit specification files are associated with multiple commits.
For specification files without a tool marker, those in the repository root (44.5\%)
and in \texttt{docs/} (39.3\%) more often have multiple commits than
those in \texttt{specs/} (19.6\%).
Detailed per-tool results, including the distribution of commit counts,
are provided in our replication package.

\noindent\textbf{Answer to RQ1.}
29.7\% of the analyzed specification files
are linked to multiple commits.
This ratio varies across SDD tools, which suggests differences in
specification maintenance practices and is consistent with
the diversity of guidelines and templates and the limited
adherence to fixed standards reported by
Franch \etal~\cite{RequirementSpecificationInterview12Companies2023Franch}.

\subsection{Are specifications revised? (RQ2)}
While RQ1 examines specification-related commit activity,
multiple commits do not necessarily imply changes to
specification content.
We therefore examine whether specifications undergo
actual content revisions.
\tabref{tab:revision_outcomes} summarizes the results for
a random sample of 10,000 specification files.
Of these, 49 were identified as templates or test fixtures,
and 934 had no retrievable initial version ($t_0$).
Manual inspection of 10 randomly selected HTTP 404 cases
identified eight unavailable repositories, one unavailable
commit, and one relocated specification.

Among the remaining 9,017 specification files, 8,334 (92.4\%) have
at least one content revision and 495 (5.5\%) have
only cosmetic changes.
For the remaining 188 (2.1\%)
files, no content revision was observed, but their version histories are incomplete.
Of these, 100 have missing
intermediate versions but an available final version,
while 88 have a missing final version.

The proportion of files with observed content revisions varies across SDD tools,
ranging from 64.4\% for Conductor
to 100.0\% for caffeine.ai.
Content revisions occur in 95.5\% of OpenSpec files and 92.3\% of Spec Kit files.
Conductor has the highest proportion of files with only
cosmetic changes (28.8\%).

\begin{table}[t]
    \caption{Sample composition and revision outcomes.
    Percentages refer to the 9,017 analyzed files.}
    \label{tab:revision_outcomes}
    \centering
    \footnotesize
    \begin{tabularx}{\columnwidth}{
        @{}>{\raggedright\arraybackslash}Xrr@{}}
        \toprule
        \textbf{Category} & \textbf{Files} & \textbf{\%} \\
        \midrule
        \textbf{Sampled} & \textbf{10,000} & \\
        \quad Initial version unavailable
        & 934 & \\
        \quad Template or test fixture
        & 49 & \\
        \midrule
        \textbf{Analyzed} & \textbf{9,017} & \\
        \quad At least one content revision
        & 8,334 & 92.4 \\
        \quad Only cosmetic changes
        & 495 & 5.5 \\
        \quad No content revision observed (intermediate gaps)
        & 100 & 1.1 \\
        \quad No content revision observed (final version missing)
        & 88 & 1.0 \\
        \bottomrule
    \end{tabularx}
\end{table}

\noindent\textbf{Answer to RQ2.}
Of the 9,017 analyzed specification files, 8,334
(92.4\%, 95\% Wilson CI [91.9\%, 93.0\%]) have at
least one observed content revision.
Although most analyzed files have content revisions,
multiple commits do not necessarily imply changes
to specification content.

\subsection{When are specifications revised? (RQ3)}
\begin{figure}[h]
    \centering
    \includegraphics[width=\columnwidth]{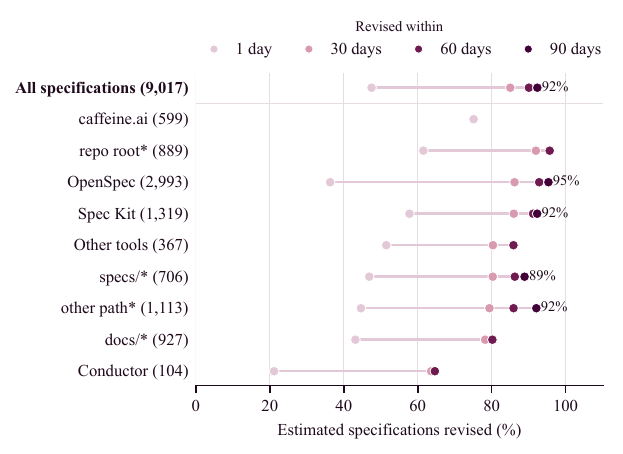}
    \caption{Kaplan--Meier estimates of the proportion of
    specification files with a first content revision within
    1, 30, 60, and 90 days after their first recorded commit
        (sample sizes in parentheses).
        $^{*}$No tool marker.
        Estimates are omitted where fewer than 30 specifications were still under observation.
    Labels show 90-day estimates.}
    \label{fig:revision_speed}
\end{figure}
Figure~\ref{fig:revision_speed} presents the estimated
proportion of specifications with a first content revision
within 1, 30, 60, and 90 days after their first recorded
commit.
Among the 9,017 analyzed specification files with multiple recorded commits,
an estimated 48\% are first revised within one day of their first recorded commit.
This proportion increases to approximately 85\%
within 30 days and 92\% within 90 days.

Revision timing varies across SDD tools.
For example, an estimated 36\% of OpenSpec specifications
are revised within one day, compared to 58\% of Spec Kit
specifications.
However, for both tools, the estimated proportion exceeds
90\% within 90 days.

\noindent\textbf{Answer to RQ3.}
Using the Kaplan--Meier estimator, we found that nearly half of
the analyzed specifications have their first revision within one day of their first recorded commit and 85\% within 30 days.
Specifications with multiple commits are thus often revised shortly after their first recorded commit,
although revision timing varies
across SDD tools.
    \subsection{Implications}\label{subsec:implications}
This section discusses the implications of our findings for
practitioners and researchers.

\noindent\textbf{Implications for practitioners.}
Our findings show that specifications with multiple
recorded commits are often revised shortly after their recorded
first commit.
When adopting SDD tools, practitioners should therefore
consider how these tools support iterative specification
refinement and manage the impact of specification changes
on generated code.

\noindent\textbf{Implications for researchers.}
Researchers studying specification evolution should
distinguish commit activity from content revisions.
Differences in revision prevalence and timing across
SDD tools also suggest that analyzing specifications
without considering their associated tools may hide
differences in development practices.
While our study examines whether and when specifications
are revised, understanding what changes remains an open
question.
To support future analyses of content revisions, our replication package provides the commit identifiers
of $t_0$ and $t_1$ for the 8,334 specification files with observed content revisions, from which the diffs
can be reconstructed.

\subsection{Threats to Validity}\label{subsec:threats-to-validity}
This section discusses threats to internal, external, and construct validity of our study.

\noindent\textbf{Threats to internal validity.}
SpecMine tracks files at their current paths, so renaming
or moving files may hide earlier commits.
Missing file versions may cause us to miss revisions
or observe them later than they occurred.
To reduce the impact of missing versions, we compared
all available versions against the initial version.
To account for right-censoring and differences in
observation duration, we used the Kaplan--Meier
estimator in RQ3.

\noindent\textbf{Threats to external validity.}
Our results are limited to public GitHub repositories
covered by SpecMine.
RQ2 and RQ3 focus on specification files with multiple
recorded commits.
To reduce sampling bias, we randomly selected 10,000
files.
Differences across SDD tools may reflect differences
in projects and development practices rather than
the tools themselves.
We therefore make no causal claims about the
influence of SDD tools on specification revisions.

\noindent\textbf{Threats to construct validity.}
We identified content revisions by comparing normalized
text rather than the meaning of specifications.
Our normalization may remove meaningful changes or
count minor edits as content revisions.
We retained checkbox changes because they may indicate
changes in task or requirement status.
We excluded templates and test fixtures to reduce
the risk of analyzing files that do not represent
project specifications.
The first recorded commit does not necessarily mark
the completion of a specification.
Early revisions may therefore reflect initial drafting
rather than subsequent maintenance.
Our estimates do not distinguish between these phases
of specification evolution.
Tool attribution based on file paths may be incorrect.
Our replication package provides file paths, assigned
categories, and the commit identifiers of $t_0$ and $t_1$
to support independent verification.
    \section{Ethical Implications}\label{sec:ethics}

We used publicly available data from SpecMine.
Although commit metadata may contain personal information,
we did not study individual developers.
As historical file versions may contain sensitive or previously
removed information, our replication package references them by
commit identifier and does not redistribute their content.
Differences across SDD tools should not be interpreted
as indicators of developer performance or tool quality,
as they may reflect different workflows and project
characteristics.

\section{Conclusion}\label{sec:conclusion}

Using SpecMine, we studied the prevalence and timing
of specification revisions across SDD tools.
29.7\% of the analyzed specification files have
multiple recorded commits.
Among the analyzed files with multiple commits, 92.4\% have at
least one observed content revision, with nearly half undergoing their first
revision within one day according to Kaplan–Meier estimates.
These numbers vary across tools, highlighting the
importance of considering tool-specific workflows and
distinguishing commit activity from content revisions.
Future work should investigate which specification
elements change and how these changes relate to
code evolution.

    \section*{Acknowledgements}
    We used Claude Code with the model Opus 5.5 and ChatGPT with the model GPT-6.2 to assist with literature search, programming, and language polishing.
    The authors reviewed and refined the generated material and take full responsibility for the final manuscript.

    \bibliographystyle{IEEEtran}
    \bibliography{references}

\end{document}